\documentclass[aps,pra,reprint,superscriptaddress,nofootinbib,longbibliography]{revtex4-2}
\pdfoutput=1
\usepackage[utf8]{inputenc}
\usepackage[english]{babel}
\usepackage[T1]{fontenc}
\usepackage{amsmath,amssymb,amsthm}
\usepackage{enumitem}
\usepackage{xcolor}
\usepackage[colorlinks=true,linkcolor=blue,citecolor=blue,urlcolor=blue]{hyperref}
\hypersetup{pdftitle={Irrealism as the failure of strict classicality}}

\newtheorem{theorem}{Theorem}
\newtheorem{corollary}{Corollary}
\newtheorem{proposition}{Proposition}
\newtheorem{lemma}{Lemma}
\theoremstyle{definition}
\newtheorem{definition}{Definition}

\newcommand{\st}{\mathbf{s}}                 % GPT state
\newcommand{\ef}{\mathbf{e}}                 % GPT effect
\newcommand{\un}{\mathbf{u}}                 % unit effect
\newcommand{\ket}[1]{|#1\rangle}
\newcommand{\bra}[1]{\langle #1|}
\newcommand{\dyad}[1]{|#1\rangle\langle #1|}
\newcommand{\id}{\mathrm{id}}                % identity map

\makeatletter
\def\l@subsection#1#2{}% no entries for subsections
\def\l@f@section{\addpenalty{\@secpenalty}\addvspace{0.3em plus\p@}}% space above each entry (the default is 1.0em)
\newcommand{\tocstop}{\let\l@section\@gobbletwo}% no entries after the point where this is written to the contents
\makeatother

\begin{document}

\title{Irrealism as the failure of strict classicality}

\author{David Schmid}
\email{davidschmid10@gmail.com}
\affiliation{Perimeter Institute for Theoretical Physics, 31 Caroline Street North, Waterloo, Ontario Canada N2L 2Y5}
\author{Roberto D. Baldij\~ao}
\email{rbaldijao@perimeterinstitute.ca}
\affiliation{Perimeter Institute for Theoretical Physics, 31 Caroline Street North, Waterloo, Ontario Canada N2L 2Y5}
\author{John H. Selby}
\email{john.h.selby@gmail.com}
\affiliation{International Centre for Theory of Quantum Technologies, Uniwersytet Gda\'nski, ul.~Jana Ba\.zy\'nskiego 1A, 80-309 Gda\'nsk, Poland}

\date{\today}

\begin{abstract}
Bilobran and Angelo proposed a criterion for assigning elements of reality to quantum systems---that an observable has a definite value for a given state if and only if a minimally disturbing measurement of that observable leaves the state unchanged, when its outcome is ignored. This criterion extends the eigenstate--eigenvalue link from pure states to density operators, and so we suggest that it is best viewed as a proposal towards a new interpretation of quantum theory. We argue that this interpretation faces similar difficulties to those faced by the eigenstate--eigenvalue link itself, and that attempts to fix it require radical moves like extreme forms of relationalism.
However, Fucci and Angelo also define a  criterion for a full {\em theory} to be `realist'---namely, that the above condition holds for every state and measurement in the theory. This theory-level criterion does not face the same difficulties. In fact, we prove that it coincides with an independently motivated notion of classicality: that of strict classicality in the framework of generalized probabilistic theories. For composite systems, this equivalence requires the assumption of tomographic locality; without it, an irreality-free theory can differ from classical probability theory, but only by an exotic form of entanglement that local measurements cannot detect. This clarifies the relationship between irrealism (the failure of the theory-level criterion) and other foundational forms of nonclassicality like failures of noncontextuality, failures of macroscopic realism, and incompatibility.
\end{abstract}

\maketitle

\tableofcontents

\section{Introduction}

In classical physics, a measurement can reveal a property of a system without changing the system in any way. In quantum theory, a measurement that provides information generally disturbs the state. A line of work that was initiated by Bilobran and Angelo (BA) takes this contrast as the basis of a criterion for when an observable has a definite value~\cite{bilobran2015measure}. They call an observable $A$ on a quantum system an element of reality for a state $\rho$ (for short, \emph{real} for $\rho$) if a minimally disturbing measurement of $A$ whose outcome is not read leaves $\rho$ unchanged. This must hold whether $\rho$ is the state of the system on which $A$ is measured, or the joint state of that system and other systems. A failure of the criterion is then called {\em irrealism}. The criterion has been quantified and axiomatized~\cite{orthey2022quantum}, related to complementarity~\cite{dieguez2018information}, assessed in an experiment~\cite{dieguez2022experimental}, and used to define purported notions of nonlocality~\cite{gomes2018nonanomalous,gomes2019resilience} and emergence of classicality~\cite{fucci2025emergence}. Most recently, Fucci and Angelo (FA) extended it to generalized probabilistic theories (GPTs), and called a theory realist if the criterion holds for all of its states and measurements~\cite{fucci2024theory,fucci2025probing}. That is, in such a theory, one can implement every possible measurement on a system in a manner that does not disturb the system.

These works contain two different proposals, which we assess separately. The first is BA's condition for one observable and one state, which we call the \emph{observable--state criterion}. The second is the condition introduced by FA for full GPTs, which we call the \emph{theory-level criterion}. The literature speaks of irrealism when either criterion fails. For reasons we explain below, we use the word only for the failure of the theory-level criterion. We say that a system or a theory that satisfies this criterion is \emph{irreality-free}, and that one that does not is \emph{irrealist}.

The observable--state criterion is presented by BA as an operational criterion that lets us determine when an observable has a definite value. The condition to be checked (whether a minimally disturbing measurement of that observable does not disturb the state, when its outcome is ignored) is indeed operational, but the claim that it determines the elements of reality that exist for a system is not. By specifying what properties a system has, the criterion essentially specifies a new interpretation. Indeed, BA's proposal is a straightforward generalization of the eigenstate--eigenvalue link, according to which an observable on a system has a definite value if and only if the state of the system is an eigenstate of that observable---a link which forms the central assumption of the orthodox (textbook) interpretation of quantum theory~\cite{schmid2026textbook}. Thus, we suggest that BA's observable--state criterion is better viewed as a proposal towards a new interpretation: a cousin of the orthodox interpretation, but wherein the properties of a system are read off a density operator rather than a pure state (Sec.~\ref{sec:critique}).

The eigenstate--eigenvalue link itself is rejected in almost all existing interpretations. Worse, it leads to contradictions~\cite{schmid2025copenhagenish,schmid2026textbook} when it is added to the operational axioms of quantum theory, unless one makes radical assumptions such as relationalism. These facts apply just as much to BA's proposal for the observable--state criterion. In fact, the situation is arguably worse, since in BA's proposal the  elements of reality are a function of the density operator rather than the pure state, and this is hard to square with the fact that density operators scramble together information about what an agent knows as well as what properties a system has. Consequently, the elements of reality in this proposal change when agents gain or forget information about the relevant systems. 
Thus, even if one wishes to avoid contradiction by accepting relationalism, it seems that the relationalism required is especially exotic---with the properties of a system only having meaning relative to a description (rather than merely relative to some particular observer or interacting system).

The theory-level criterion is a different matter. It {\em can} be motivated operationally, without reference to any interpretation. In fact, we prove that it coincides with a pre-existing and independently motivated notion of classicality, namely strict classicality~\cite{Schmid2024reviewreformulation}: the state and effect space of an irreality-free system is a simplex and its dual hypercube, and the transformations are exactly the substochastic maps (Theorem~\ref{thm:main}). More precisely, each system of an irreality-free theory is, when considered on its own, identical to a system in the strictly classical GPT, i.e., classical probability theory. We call such a system \emph{locally simplicial}. The core of this result is the known fact that information which can be obtained without disturbance must be classical~\cite{barnum2011information,barrett2006GPT,heinosaari2019nofree,dariano2020information}. This greatly extends the observation of FA that classical statistical mechanics satisfies their criterion and that quantum theory does not~\cite{fucci2024theory}.

Now consider a theory in which every system is irreality-free, and hence locally simplicial. This does not immediately imply that the theory is exactly classical probability theory, since one can find exotic theories in which all systems are locally simplicial, and yet where the composition rule is exotic~\cite{dariano2020classicality,soltani2025decoupling}. In classical probability, the set of pure states of a composite system is simply the Cartesian product of the sets of pure states of its parts, while in these exotic theories, composing two systems additionally generates new holistic degrees of freedom.
However, we prove that, under the assumption of tomographic locality~\cite{hardy2001five,barrett2006GPT} (meaning that product states and effects suffice for tomography of multipartite processes), any theory whose systems are all irreality-free is exactly classical probability theory.

It follows from the equivalence of irreality-freeness and strict classicality that irrealism is a weak form of nonclassicality: many of the other notions of nonclassicality in the foundations literature imply it, at least under tomographic locality, and it implies none of them in general (Sec.~\ref{sec:discussion}). First, for a single system and for any tomographically local theory, every proof of contextuality~\cite{Spekkens2005,SchmidGPT} is a proof of irrealism, but not conversely: an irreality-free theory must contain every process in classical probability theory (every stochastic process), whereas the noncontextual theories also include those obtained from it by disallowing some stochastic processes. These are  called epistemically restricted theories~\cite{Spekkens2007,Bartlett2012,Spekkens2016,Catani_2023,catani2022replycommentwhyinterference}---the GPT subtheories~\cite{Schmid2025shadowssubsystemsof} of classical probability theory. Second, the incompatibility of measurements implies irrealism, but irrealism does not in general imply incompatibility. Third, in a tomographically local theory, the irreality-free systems are exactly the systems that satisfy macroscopic realism in the formulation of Ref.~\cite{Schmid2024reviewreformulation} (except that macroscopic realism is required of macroscopic systems only). Several of these relationships rely on tomographic locality, and we show by examples from the literature how they change when it fails. 

In a theory that is {\em not} tomographically local, a locally simplicial system need not be irreality-free, because an instrument that leaves undisturbed every state of the system itself can still disturb the joint states of that system and other systems. (In a tomographically local theory this cannot happen, and a system is irreality-free if and only if it is locally simplicial.) For the same reason, the theory-level criterion as FA state it, with reference only to the states of each system by itself, is appropriate only for tomographically local theories.\footnote{In private communication, Fucci informs us that future versions of Ref.~\cite{fucci2024theory} will indeed adopt the joint-state form of the definition.} We give its generalization to arbitrary GPTs, which refers also to the joint states of a system and other systems (Sec.~\ref{sec:definition}).
In any GPT, an instrument that leaves undisturbed every state of a system can change a joint state only in its holistic component, the part that no pair of local measurements detects, and an irreality-free system can be entangled with other systems only through that component~\cite{baldijao2026tomographically} (Sec.~\ref{sec:composite}). So an irreality-free theory differs from classical probability theory at most by this form of entanglement, which is provably useless for Bell nonlocality, steering, and teleportation~\cite{baldijao2026tomographically}.

Finally, our work sheds light on the problem of testing irrealism experimentally (Sec.~\ref{sec:experiments}). A simple point that we make is that the observation that a measurement disturbs a state does not demonstrate irrealism, essentially because of a clumsiness loophole like the one in the literature on the Leggett--Garg inequalities~\cite{leggett1985quantum,wilde2012addressing}. More interestingly, we propose a better kind of test of irrealism, based on theory-agnostic tomography~\cite{bounding2021,grabowecky2021experimentally}. What such an experiment can certify depends on which kind of tomographic completeness is assumed. If one assumes only that the implemented preparations and measurements are tomographically complete for each other (relative tomographic completeness), then irrealism and contextuality can only be certified together. If one assumes that they are tomographically complete for the system itself (full tomographic completeness), then irrealism can sometimes be certified without contextuality.

\section{The observable--state criterion for irrealism}\label{sec:criterion}

\subsection{The criterion for the state of a system by itself}\label{sec:BA}
Let $A$ be a nondegenerate observable on a quantum system $S$ of finite dimension $d$, with eigenstates $\ket{a}$. In this subsection the state in question is the state $\rho$ of $S$ itself. (BA's full definition also covers the joint state of $S$ and other systems, a case we handle in Sec.~\ref{sec:joint}.)

The state-update rule for a measurement of $A$ is described by an instrument, that is, a set of completely positive maps $\{T_a\}_a$, one for each outcome, where $T_a(\rho)$ is the unnormalized state after outcome $a$, and its trace is the probability $\bra{a}\rho\ket{a}$ of that outcome. Because $A$ is nondegenerate, an instrument for it can depend on $\rho$ only through this probability, so every instrument for $A$ has the form
\begin{equation}\label{eq:instrument}
T_a(\rho)=\bra{a}\rho\ket{a}\,\sigma_a ,
\end{equation}
with a fixed state $\sigma_a$ for each outcome.\footnote{\label{fn:instrument} Following Ref.~\cite{heinosaari2010nondisturbing}, let $T_a(\rho)=\sum_iK_i\rho K_i^\dagger$. Since $\mathrm{tr}\,T_a(\rho)=\bra{a}\rho\ket{a}$ for every $\rho$, we have $\sum_iK_i^\dagger K_i=\dyad{a}$. So if $\ket{\psi}$ is orthogonal to $\ket{a}$, then $\sum_i\bra{\psi}K_i^\dagger K_i\ket{\psi}=0$, that is, $K_i\ket{\psi}=0$ for every $i$. Hence $K_i=\ket{\phi_i}\bra{a}$ with $\ket{\phi_i}=K_i\ket{a}$, and $T_a(\rho)=\bra{a}\rho\ket{a}\,\sigma_a$ with $\sigma_a=\sum_i\dyad{\phi_i}$, which has unit trace.} The projection postulate (L\"uders' rule) is the choice $\sigma_a=\dyad{a}$.

Different instruments for $A$ disturb the system to different degrees, and BA's criterion requires\footnote{The condition that the instrument in question be minimally disturbing is unfortunately left implicit in many statements of the criterion in the literature, despite the fact that it makes no sense without this stipulation.} us to consider a \emph{minimally disturbing} one. Following Chiribella and Yuan~\cite{chiribella2016bridging}, we call an instrument for a measurement minimally disturbing if it leaves unchanged the statistics of every measurement that is compatible with (jointly measurable with) the measurement in question. For $A$ there is exactly one such instrument, the one given by the projection postulate. To see this, note that the measurement of $A$ is compatible with itself. Suppose that the instrument in Eq.~\eqref{eq:instrument} is applied and its outcome is not read. A second measurement of $A$ then gives the outcome $a'$ with probability $\sum_a\bra{a}\rho\ket{a}\bra{a'}\sigma_a\ket{a'}$, and this is equal to $\bra{a'}\rho\ket{a'}$ for every $\rho$ only if $\sigma_a=\dyad{a}$. That choice also leaves unchanged the statistics of every other measurement that is compatible with $A$, because the effects of such a measurement are diagonal in the eigenbasis of $A$.

We call a minimally disturbing measurement whose outcome is not read an \emph{unread} measurement. An unread measurement of $A$ turns the state $\rho$ into
\begin{equation}\label{eq:Phi}
\Phi_A(\rho):=\sum_a \dyad{a}\,\rho\,\dyad{a} ,
\end{equation}
and BA's criterion is that $A$ is real for $\rho$ exactly when the unread measurement does not disturb the state:
\begin{equation}\label{eq:BA}
A \text{ is real for } \rho \;\Longleftrightarrow\; \Phi_A(\rho)=\rho .
\end{equation}
The map $\Phi_A$ removes the coherence between the eigenstates of $A$.
So $A$ is real for $\rho$ if and only if $\rho$ has no coherence in the eigenbasis of $A$, that is, if and only if $\rho$ is a mixture of eigenstates of $A$, as the irrealism literature notes~\cite{bilobran2015measure,orthey2022quantum,fucci2025probing}.

The mixtures of eigenstates of $A$ form a simplex, which we denote by $\Delta_A$. The minimally disturbing measurement of $A$ discriminates the vertices of this simplex and leaves them unchanged, so the states in $\Delta_A$, together with this measurement, form a classical $d$-level system. Observables with different eigenbases give different simplices, and only the maximally mixed state lies in all of them.

BA's argument for the criterion is the following. The minimally disturbing measurement of $A$ is repeatable: if it is repeated immediately, it gives the same outcome with certainty. BA's premise is that $A$ is therefore real immediately after the measurement. The agent who made the measurement can predict the outcome of the repetition with certainty, and by the criterion of Einstein, Podolsky and Rosen (EPR)~\cite{einstein1935complete} there is then a corresponding element of reality. On this premise, $A$ has a definite value in the state $\Phi_A(\rho)$. If $\Phi_A(\rho)=\rho$, BA conclude that the measurement merely revealed a value that was already there.

BA give the criterion as a definition, and as both necessary and sufficient.
Where the criterion fails, the observable is said to be indefinite, and the claim is that there is no corresponding element of reality. EPR, in contrast, took their criterion to be only a sufficient condition for the existence of an element of reality, as the irrealism literature itself notes~\cite{dieguez2018information}. This makes BA's criterion a dramatically stronger assumption than EPR's---one that is incompatible with most existing interpretations of quantum theory (Sec.~\ref{sec:critique}) and that is much harder to motivate. (Indeed, taking the criterion to be necessary amounts to assuming that the density operator is a complete description of the system, which is the assumption EPR's argument was directed against.)

\subsection{The criterion for the joint state of a system and other systems}\label{sec:joint}
BA state their definition for the general case in which $S$ is one part of a larger system. Let $E$ stand for the other parts, and let $\rho_{SE}$ be the joint state. The measurement of $A$ is made on $S$ alone, so the unread measurement turns $\rho_{SE}$ into $(\Phi_A\otimes\id)(\rho_{SE})$, where $\id$ is the identity map on $E$. BA's definition is
\begin{equation}\label{eq:BAjoint}
A \text{ is real for } \rho_{SE} \;\Longleftrightarrow\; (\Phi_A\otimes\id)(\rho_{SE})=\rho_{SE} .
\end{equation}
Equation~\eqref{eq:BA} is the special case in which there are no other systems. Equation~\eqref{eq:BAjoint} holds if and only if
\begin{equation}\label{eq:cq}
\rho_{SE}=\sum_a p_a\,\dyad{a}\otimes\rho_{E|a} ,
\end{equation}
with probabilities $p_a$ and states $\rho_{E|a}$ of $E$. So $S$ and $E$ may be correlated only through the value of $A$. No entangled state is of this form, and not every separable state is.

The condition for the joint state can also be stated in terms of states of $S$ alone. Suppose that a measurement is made on $E$, and that it gives the outcome with effect $F$. This leaves $S$ in the state $\mathrm{tr}_E[(\mathbf{1}\otimes F)\rho_{SE}]$, up to normalization. We call the states that arise in this way, for all outcomes of all measurements on $E$, the conditional states of $S$. Equation~\eqref{eq:cq} holds if and only if every conditional state of $S$ is a mixture of eigenstates of $A$. So $A$ is real for the joint state if and only if $A$ is real, in the sense of Eq.~\eqref{eq:BA}, for every conditional state of $S$. All the observables on $S$ are real for a joint state exactly when $S$ is maximally mixed and uncorrelated with $E$, and BA describe such a state as fully classical.

The reduced state $\rho_S$ is one of the conditional states, namely the one for $F=\mathbf{1}$. Hence if $A$ is real for the joint state, it is real for the reduced state. The converse fails. Let two qubits be in the state $\ket{\Psi}=(\ket{00}+\ket{11})/\sqrt2$. The reduced state of the first qubit is maximally mixed, so $\sigma_z$ on the first qubit is real for the reduced state. But $\sigma_z$ on the first qubit is not real for $\ket{\Psi}$: a measurement of $\sigma_x$ on the second qubit leaves the first qubit in an eigenstate of $\sigma_x$, which is not a mixture of eigenstates of $\sigma_z$. The same happens whenever $A$ is real for a mixed state $\rho_S$: the state $\rho_S$ is the reduced state of some entangled pure state of $S$ and a second system (a purification of $\rho_S$), and $A$ is not real for that pure state.

BA's main conclusions rest on this difference between the reduced state and the joint state. They call an observable that is real for the reduced state and not real for the joint state locally definite and globally indefinite. They conclude that whether an observable on $S$ is real cannot be settled separately from the other systems, and they regard this as a violation of Einstein's separability principle~\cite{bilobran2015measure}.

\section{Concerns about the observable--state criterion}\label{sec:critique}

The observable--state criterion is indeed defined in an operational manner. However, the claim that it tracks whether or not a given observable has a definite value is a highly interpretation-dependent claim. In this section we argue that BA's approach is essentially a proposal towards a new interpretation of quantum theory, and we discuss what would be needed to flesh this out into a full interpretation.

A first clue that the criterion is problematic is that it is an extension of the eigenstate--eigenvalue link, which is itself difficult to maintain. The link says that a system has a definite value of an observable if and only if its state is an eigenstate of that observable, which coincides with BA's Eq.~\eqref{eq:BA} when applied to pure states. (For mixed states it extends the link: $A$ has a definite value if and only if $\rho$ is a mixture of eigenstates of $A$.) The eigenstate--eigenvalue link is the backbone of the orthodox (textbook) interpretation~\cite{schmid2026textbook}. The textbook postulates of quantum theory say how to compute the probabilities of the outcomes of measurements, and by themselves they say nothing about which properties a system has.\footnote{At least, this is the case in their operational formulation. Some presentations bake the eigenstate--eigenvalue link into the statement of the postulates themselves---usually without recognizing it.} So, the link is typically added to the textbook postulates (usually implicitly) in order to transform the postulates from a mere recipe for making predictions into a realist theory, that is, a theory that says what properties systems have. But the resulting theory is inconsistent~\cite{schmid2026textbook,schmid2024reviewanalysisextendedwigners}. The postulates allow two descriptions of a measurement. In the description with a collapse, the measured system ends in an eigenstate of the measured observable, so by the link the observable has a definite value. In the description without a collapse, in which the measuring apparatus is treated as a quantum system, the system and the apparatus end in an entangled state. This state is not an eigenstate of the measured observable, so by the link the observable has no definite value. One and the same situation is thus assigned contradictory properties.

Taking BA's observable--state criterion seriously as the condition for when a given system has a given property means adopting what is essentially just a modified version of orthodox quantum theory---one framed within the church of the smaller Hilbert space instead of the church of the larger Hilbert space. That is, it reads the properties of a system off the density operator rather than off of a vector in a Hilbert space.

As such, it is not an interpretation-neutral criterion of reality, but rather a proposal towards a new interpretation of quantum theory.
Indeed, in most existing interpretations of quantum theory, the mathematical condition of Eq.~\eqref{eq:BA} does not accurately identify the properties of a given system. In Bohmian mechanics~\cite{bohm1952i,bohm1952ii}, the properties of a system are fixed by the positions of its particles, and are not a function of the wave function. In collapse theories~\cite{Maudlin2019PoPQT}, the fundamental properties of a system are either matter densities or  discrete events (`flashes') at which the collapses are centred; neither is found by asking whether a density operator is a mixture of eigenstates of some observable. In the many-worlds interpretation~\cite{everett1957}, what exists is the universal wave function, and an observable has a definite value only relative to a branch of it, where the branches are picked out by decoherence and not by Eq.~\eqref{eq:BA}. In general Copenhagenish interpretations~\cite{schmid2025copenhagenish}, the quantum state does not represent the properties of a system at all.

\subsection{Fleshing out the interpretation}\label{sec:notsufficient}

If one wants to consider this proposal seriously, ideally one would develop it into a full interpretation---an exact specification of an ontology and dynamics. An immediate obstacle is that the criterion takes a density operator as its input, and one and the same physical situation can be assigned different density operators, depending on how much information one has about the situation.\footnote{There are even exotic experiments known as extended Wigner's friend scenarios~\cite{schmid2024reviewanalysisextendedwigners} in which there is no clear sense in which {\em any} observer can have maximal information.} The criterion then gives different verdicts about what is real, depending on what description is used. The measurement discussed above is one case of this: since BA's proposal coincides with the orthodox interpretation for pure states, the descriptions with and without a collapse again assign contradictory properties to one and the same situation. The general case is worse still, since a density operator does not merely describe a system---it also scrambles in information about what classical information any given agent conditions on~\cite{schmid2020unscrambling}. Two examples make the point.

\emph{Example 1.} Suppose that Alice prepares a qubit in the state $\ket{{+}x}$ or in the state $\ket{{-}x}$, according to the toss of a coin. Alice knows the result of the toss. For her, the state of the qubit is $\ket{{+}x}$ or $\ket{{-}x}$, and in either case $\sigma_z$ is not real according to the criterion. Bob does not know the result of the toss. He assigns the maximally mixed state, for which $\sigma_z$ is real. So for someone who has complete information about what was done, $\sigma_z$ is not an element of reality, and ignoring some of that information supposedly creates one. It is hard to see how ignoring information could create an element of reality.

\emph{Example 2.} Suppose that two qubits are prepared in the state $\ket{\Psi}=(\ket{00}+\ket{11})/\sqrt2$. According to the criterion, $\sigma_z$ on the first qubit is not real for this state (Sec.~\ref{sec:joint}). The reduced state of the first qubit is maximally mixed, and for it $\sigma_z$ is real. So here too the observable seems to gain reality when something is ignored, in this case the second qubit.

The irrealism literature adopts this behaviour as a principle: a measure of reality must not decrease under mixing, or when a part of a system is discarded~\cite{orthey2022quantum}. In our view, what is real should not {\em increase} in these ways either, because mixing and discarding change what an agent knows or describes, and they change nothing about the systems themselves. That is, we would not personally endorse any interpretation in which {\em what is real} shifts every time an observer changes their mind about how much information to condition on.

A clear interpretation must therefore say what to make of these differing verdicts. Two possible routes forward come to mind.

\emph{Route 1: a fundamental state.} The irrealism program could provide a prescription for identifying the \emph{fundamental} state that represents every quantum system, and then insist that one apply the criterion only to this state. This is how the eigenstate--eigenvalue link itself is normally used: it is applied only to pure states, by researchers who believe that there is some true, correct pure state. This is taken to be the unique state that any observer with maximal information would use to describe the system (possibly only when the system is taken together with the other systems with which it is correlated). Approaches of this sort thus typically embrace pure states as the fundamental descriptions of a system. Researchers in the irrealism literature presumably do not want to do that, since the whole program would then reduce to the standard eigenstate--eigenvalue link, and there would have been no point in extending it to mixed states. So the fundamental state of a system would in general have to be a mixed state, even for an observer with maximal information. We are not aware of any proposal of this kind, and it is unclear whether any such proposal would still be operationally decidable.

\emph{Route 2: relationalism.} Alternatively, the program could embrace relationalism, that is, the view that what is real is relative rather than absolute. The different verdicts above would then not necessarily conflict with one another, since each would hold only relative to, say, the information included in the description and conditioned on by the agent. This is likely close to the view of BA, who state that whether an element of reality exists or not ``depends on how the reality is probed''~\cite{bilobran2015measure}. Similarly, Savi and Angelo~\cite{savi2021quantum} argue that irrealism ``is not absolute'', with an example in which the position of a particle is real relative to one quantum reference frame and not real relative to another (in each case, the position in question is the one relative to that frame). In their account, physical systems rather than agents play the role of observers, and the descriptions relative to different frames are related by a unitary transformation that leaves the total information unchanged, an invariance that they liken to that of the interval in special relativity.

As far as we can see, however, the form of relationalism that this route forward would require is much more exotic than seems to be recognized in the existing literature. First of all, the dependence of one's description on one's reference frame is not usually considered a form of relationalism at all; it holds in virtually all theories. Even in special relativity, one can find a single account of the world that unifies the descriptions that hold relative to each different reference frame. 
The different verdicts in our examples above, by contrast, concern one and the same observable, and they arise with just a change in description, not any change of reference frame. What would be needed here is relationalism in the much more exotic sense, as it is used in quantum foundations (e.g., in relational quantum mechanics~\cite{rovelli1996relational}), in which the facts themselves are relative, with no single, observer-independent account that can unify them.
This is highly radical relative to the orthodox interpretation or to traditional realist views~\cite{schmid2026textbook}. 

Second, the form of relationalism that the observable--state criterion calls for seems {\em especially} exotic since---once again---applying the condition to a density operator implies that every different state of knowledge that an observer could have about how a system was prepared could lead to a different assignment of elements of reality. Even for one and the same observer, what is real depends on which systems are included in the description, how much information is conditioned on, and so on. 
What is real here thus seems to be defined only relative to a \emph{description}---to what one knows and to which systems one includes---and not merely to an observer or an interacting system. In relational quantum mechanics, for instance, a variable takes a value relative to a physical system that has interacted with it, and what any agent knows, or chooses to include in a description, plays no role. Here, by contrast, an element of reality can appear when information is ignored or a system is left out, even if (as for $\sigma_z$ in Example~1) no system has interacted with the qubit in a way that records that observable.

Of course, there may be still other ways to flesh out the criterion. We leave it to proponents of this criterion to do so, and to motivate why the resulting approach is preferable to existing interpretations. The remainder of this work instead focuses on the theory-level criterion of FA~\cite{fucci2024theory}, which asks that the condition hold for all the states and measurements\footnote{This extension to arbitrary measurements also undermines the observable--state criterion, since the condition can hold for a measurement that does not reveal any property of the system. For example, a noisy measurement of a classical bit can be implemented without disturbing any state, so it is real for every state, although its outcome is partly random. In such cases, EPR's argument from predictability to being an element of reality does not go through.} of a theory, and which we will show is natural and ultimately very simple.

\section{The theory-level criterion for irrealism}\label{sec:gpt}\label{sec:definition}

We now turn from the observable--state criterion to the theory-level criterion: that every measurement can be implemented without disturbing any state. To state it precisely, we first introduce the framework of GPTs and express the observable--state criterion in it, as FA do. We then define the theory-level criterion and extend it to theories that are not tomographically local. In Sec.~\ref{sec:theorem}, we classify the theories that satisfy it.

The framework of GPTs~\cite{hardy2001five,barrett2006GPT,MullerGPT,plavala2023general} gives a unified language for describing arbitrary physical theories, in terms of the  probabilities that they assign to the outcomes of experiments. Each theory specifies the physical degrees of freedom (the systems) and the ways these can be prepared, transformed, and measured (the processes). Any composition of processes in the theory must of course be another valid process in the theory, and the theory must specify how to assign a probability to every circuit of processes describing a complete experiment. As is standard, we take every system to be finite-dimensional, and we take a GPT to be closed under classical control (the choice of a process can depend on the outcomes of earlier processes), under classical postprocessing of outcomes, and under limits (the limit of a convergent sequence of instruments is an instrument).
We refer the reader to Refs.~\cite{MullerGPT,plavala2023general} for an introduction to GPTs.

Let $\{T_k\}_k$ be an instrument for a measurement $\{\ef_k\}_k$ on a system $S$. If the outcome is not read, the instrument turns the state $\st$ into $\sum_kT_k(\st)$. So the instrument \emph{leaves the state $\st$ undisturbed} if
\begin{equation}\label{eq:undisturbed}
\sum_k T_k(\st)=\st .
\end{equation}
FA call a measurement $Y$ real for a GPT state if a minimally disturbing, unread measurement of $Y$ does not change the statistics of any later measurement~\cite{fucci2024theory}; that is, if Eq.~\eqref{eq:undisturbed} holds for a minimally disturbing instrument for $Y$.

The way this criterion is written, it only demands that the instrument does not disturb states {\em on its input system}. But in some theories, there exist instruments that leave undisturbed every state of their input system and yet that disturb some joint states of that system when taken together with another system; fermionic quantum theory is an example~\cite{dariano2020information}. To handle the general case, then, one must use a more general definition~\cite{dariano2020information}, that the instrument moreover does not disturb any joint state $\Psi_{SE}$ of $S$ {\em together with any other system} $E$, when the instrument acts only on $S$:
\begin{equation}\label{eq:jointundisturbed}
\sum_k\,(T_k\otimes\id_E)(\Psi_{SE})=\Psi_{SE} .
\end{equation}

For a given joint state $\Psi_{SE}$, Eq.~\eqref{eq:jointundisturbed} for a minimally disturbing instrument is the observable--state criterion for an arbitrary GPT, the counterpart of Eq.~\eqref{eq:BAjoint}. We say that an instrument is \emph{fully nondisturbing} if Eq.~\eqref{eq:jointundisturbed} holds for every joint state $\Psi_{SE}$ of $S$ and every other system $E$ (which implies that Eq.~\eqref{eq:undisturbed} holds for every state $\st$ of $S$).

For a large class of GPTs known as {\em tomographically local} GPTs, however, an instrument cannot leave undisturbed every state of its input system and still disturb a joint state. A theory is tomographically local~\cite{wootters1990local,hardy2001five,barrett2006GPT} if every joint state of two systems $S$ and $E$ is determined by the probabilities that it assigns to all product effects $\ef_S\otimes\mathbf{f}_E$, where $\ef_S$ is an effect on $S$ and $\mathbf{f}_E$ is an effect on $E$. (Examples of tomographically local theories are quantum theory, classical probability theory, boxworld~\cite{barrett2006GPT}, and the toy theory~\cite{Spekkens2007}; examples of tomographically nonlocal theories are real quantum theory~\cite{hardy2012limited}, fermionic quantum theory~\cite{dariano2014fermionic}, bilocal classical theory~\cite{dariano2020classicality}, and twirled~\cite{twirling} and swirled~\cite{ying2025whether,soltani2026twirled} worlds.)

\begin{lemma}\label{lem:TL}
In a tomographically local GPT, an instrument on a system $S$ that leaves undisturbed every state of $S$ is fully nondisturbing (i.e., does not disturb any joint state on $SE$ for any extra system $E$). Equation~\eqref{eq:undisturbed} then holds for every state $\st$ of $S$ if and only if Eq.~\eqref{eq:jointundisturbed} holds for every joint state $\Psi_{SE}$ of $S$ and every other system $E$.
\end{lemma}

\begin{proof}
Intuitively, this is because in a tomographically local theory a transformation $T$ on $S$ is fully determined by what it does to the states of $S$~\cite{chiribellapurification,dariano2020information}; then, if $T(\st)=\st$ for all states $\st$ of $S$, this implies that $T=\id_S$.

More explicitly, let $\{T_k\}_k$ be the instrument, and let $T:=\sum_kT_k$ be the transformation that it implements when its outcome is not read. By hypothesis, say that $T(\st)=\st$ for every state $\st$ of $S$, so that Eq.~\eqref{eq:undisturbed} is satisfied. Let $\Psi_{SE}$ be a joint state of $S$ and any other system $E$. We must show that the joint state $(T\otimes\id_E)(\Psi_{SE})$ that the unread measurement produces is equal to $\Psi_{SE}$, as in Eq.~\eqref{eq:jointundisturbed}. Since the theory is tomographically local, it suffices to show that these two joint states assign the same probability to every product effect $\ef_S\otimes\mathbf{f}_E$. Applying the effect $\mathbf{f}_E$ to $E$ in the state $\Psi_{SE}$ leaves $S$ in the unnormalized state
\begin{equation}\label{eq:conditionalstate}
\Psi_{S|\mathbf{f}}:=(\id_S\otimes\mathbf{f}_E)(\Psi_{SE}) ,
\end{equation}
which we call a \emph{conditional state} of $S$, as in Sec.~\ref{sec:joint}. In the state $(T\otimes\id_E)(\Psi_{SE})$, the transformation $T$ acts on $S$ and the effect $\mathbf{f}_E$ acts on $E$, so the two can be applied in either order:
\begin{align}
(\id_S\otimes\mathbf{f}_E)\big[(T\otimes\id_E)(\Psi_{SE})\big]&=T\big[(\id_S\otimes\mathbf{f}_E)(\Psi_{SE})\big]\nonumber\\
&=T\big(\Psi_{S|\mathbf{f}}\big) .\label{eq:commute}
\end{align}
Now $\Psi_{S|\mathbf{f}}$ is a multiple of a state of $S$, and $T$ is linear and leaves every state of $S$ unchanged, so $T(\Psi_{S|\mathbf{f}})=\Psi_{S|\mathbf{f}}$. Applying $\ef_S$ to both sides of Eq.~\eqref{eq:commute} therefore gives
\begin{align}
(\ef_S\otimes\mathbf{f}_E)\big[(T\otimes\id_E)(\Psi_{SE})\big]&=\ef_S\big(\Psi_{S|\mathbf{f}}\big)\nonumber\\
&=(\ef_S\otimes\mathbf{f}_E)(\Psi_{SE}) ,\label{eq:pairequal}
\end{align}
where the second equality is the definition of the conditional state in Eq.~\eqref{eq:conditionalstate}. So the two joint states assign the same probability to every product effect, and hence they are the same state.
\end{proof}

We say that a measurement \emph{can be implemented without disturbance} if the theory contains a fully nondisturbing instrument for it. (Note that for any given measurement in any given theory, there are many instruments consistent with it---i.e., many logically possible state-update rules. Here we require only that at least one instrument consistent with it is fully nondisturbing.)

We can use this to define the theory-level criterion for an arbitrary GPT, as follows.

\begin{definition}\label{def:fiwd}
A GPT system is \emph{irreality-free} if every measurement on it can be implemented without disturbance, and \emph{irrealist} otherwise. A theory is irreality-free if all of its systems are.
\end{definition}

We do not follow FA in calling such a theory realist~\cite{fucci2024theory}. Realism is not a property of a mathematical formalism per se. A theory can be said to be realist or not only once its formalism is coupled with an account of how that formalism maps onto elements of reality. Even quantum theory has been given many different realist interpretations~\cite{Maudlin2019PoPQT}. A GPT specifies the operational statistics and nothing else, so calling it `realist' can therefore at most mean that it is `easily given a realist account'. But on that reading, the term maps better onto the class of noncontextual theories than it does onto the irreality-free theories. This is why we call a theory or a system that satisfies the theory-level criterion \emph{irreality-free}, and one that does not \emph{irrealist}.
(Also, we will see that the concepts of relevance to the theory-level criterion for irrealism are simply information-without-disturbance~\cite{barnum2011information,barrett2006GPT,heinosaari2019nofree,dariano2020information} and, in tomographically local theories, the strictly classical GPT~\cite{barrett2006GPT,Schmid2024reviewreformulation}. As these terms are both more descriptive and more widely known, we recommend their use instead of irrealist and irreality-free.)

\section{Irreality-free systems are locally simplicial}\label{sec:theorem}

We now come to our main result, proving that every irreality-free GPT system is, when considered on its own, identical to a system of the unique {\em strictly classical} GPT, and that a tomographically local theory whose systems are all irreality-free is exactly this GPT. This is the GPT whose systems can be viewed as classical variables and whose processes are all and only the substochastic maps between those variables. (Essentially, it is classical probability theory, sometimes called SubStoch.) We refer to its systems as \emph{simplicial systems}.\footnote{Note that the term simplicial is taken as jargon, requiring that not only is the state space a simplex, but its effect space is the full dual of that simplex (the hypercube).}

To state the first part of this result precisely, we need a notion that refers only to a system considered on its own. We say that a GPT system is \emph{locally simplicial} if its state space is a simplex, its effect space is the dual hypercube (containing every function from the set $\Lambda$ of the simplex's vertices to $[0,1]$), every substochastic map on $\Lambda$ is the action of some transformation of the theory on the states of the system, and every set of substochastic maps on $\Lambda$ that sum to a stochastic map is the action of some instrument of the theory on those states. The strictly classical GPT is the one in which every system is locally simplicial, and in which two systems with vertex sets $\Lambda_1$ and $\Lambda_2$ compose to the system with vertex set $\Lambda_1\times\Lambda_2$. For more details about this GPT, see Ref.~\cite{schmid2026textbook}.

Note that this notion concerns only the system itself: its states, its effects, and the way in which transformations and instruments act on its own states. It does not concern the way in which its transformations and instruments act on the joint states of the system together with other systems, or the way in which the system composes with other systems. In a theory that is not tomographically local, these are not determined by the properties above, so that a locally simplicial system need not behave like a simplicial system in every respect (see Sec.~\ref{sec:composite}).

\begin{theorem}\label{thm:main}
Let $S$ be an irreality-free GPT system. Then, the system is locally simplicial, with its state and effect space being a simplex and its dual. If every system of the theory is irreality-free, and if the theory is tomographically local, then the theory is exactly the strictly classical GPT (i.e., it is classical probability theory).
\end{theorem}

\begin{proof}
The proof has four parts. The first three show that an irreality-free system $S$ is locally simplicial: (a) its state space is a simplex; (b) its effect space is the dual of that simplex; and (c) every substochastic map on its vertices is the action of some transformation of the theory on its states (and similarly for instruments). Part (d) shows that a tomographically local theory in which every system is irreality-free is classical probability theory.

\emph{Part (a): the state space of $S$ is a simplex.} This is in substance the known result that information which can be obtained without disturbance is classical~\cite{barnum2011information,barrett2006GPT,heinosaari2019nofree,dariano2020information}. Take any measurement on $S$, and an instrument $\{T_k\}_k$ for it that leaves every state of the system undisturbed. Say that Eq.~\eqref{eq:undisturbed} holds for a pure state $\st$, so that $\sum_k T_k(\st)=\st$, where the left-hand side is a sum of unnormalized states. Each of them must be proportional to $\st$, because a pure state cannot be written as a mixture of other states. Moreover, the normalization factor is given by the probability of outcome $k$, namely $\ef_k(\st)$, so
\begin{equation}\label{eq:eigen}
T_k(\st)=\ef_k(\st)\,\st \quad\text{for every pure state } \st .
\end{equation}
That is, $T_k$ maps every pure state to a multiple of itself. We now show that this is possible for every measurement only if the pure states of $S$ are linearly independent.

Suppose (for proof by contradiction) that the state space is not a simplex. Then some of the pure (convexly-extremal) states in the state space must be linearly dependent. Let $n$ be the smallest number of distinct pure states that are linearly dependent, and let $\st_1,\dots,\st_n$ be such states, so that
\begin{equation}\label{eq:relation}
\sum_{i=1}^{n}c_i\,\st_i=0
\end{equation}
for some real numbers $c_i$ that are not all zero. Every $c_i$ is nonzero, because otherwise fewer than $n$ of these states would be linearly dependent, and of course $n\geq2$. Because $\st_1$ and $\st_2$ are distinct states, some measurement has an effect $\ef_k$ with $\ef_k(\st_1)\neq\ef_k(\st_2)$. For this measurement, apply $T_k$ to both sides of Eq.~\eqref{eq:relation}. Since $T_k$ acts linearly on the states of $S$, and since Eq.~\eqref{eq:eigen} gives $T_k(\st_i)=\ef_k(\st_i)\,\st_i$ for each of the pure states $\st_i$, the result is
\begin{equation}\label{eq:relationk}
\sum_{i=1}^{n}c_i\,\ef_k(\st_i)\,\st_i=0 .
\end{equation}
Now subtract from this equation $\ef_k(\st_1)$ times Eq.~\eqref{eq:relation}. In the difference, the coefficient of each $\st_i$ is $c_i\,[\ef_k(\st_i)-\ef_k(\st_1)]$, which is zero for $i=1$. So $\st_1$ drops out, and what remains is
\begin{equation}\label{eq:shorter}
\sum_{i=2}^{n}c_i\,\big[\ef_k(\st_i)-\ef_k(\st_1)\big]\,\st_i=0 .
\end{equation}
This is a linear relation among the $n-1$ pure states $\st_2,\dots,\st_n$ alone. The coefficient of $\st_2$ in it is nonzero, because $c_2\neq0$ and $\ef_k(\st_2)\neq\ef_k(\st_1)$. So these $n-1$ distinct pure states are linearly dependent, which contradicts the choice of $n$ as the smallest number of distinct pure states that are linearly dependent. Hence the state space is a simplex.

\emph{Part (b): the effect space of $S$ is the full dual of the simplex.} The argument follows Ref.~\cite{selby2026indistinguishability}.
Distinct vertices are distinct states, so for every two vertices there is a measurement with an outcome that is more probable in one of them than in the other. Since $S$ is assumed to be irreality-free, every such measurement can be implemented without disturbance, and nondisturbing measurements can be repeated any number of times. By sufficiently many repetitions of the (potentially different) nondisturbing measurements discriminating each pair of vertices, one can thus discriminate all of the vertices  with as small a probability of error as desired, and perfectly in the limit. Since we take GPTs to be closed under composition and under limits, the theory therefore contains the measurement that discriminates the vertices perfectly---the ideal classical measurement. Like every measurement on $S$, it has a fully nondisturbing instrument, because $S$ is irreality-free. Postprocessings of this measurement then allow one to generate any other classical measurement, which is to say that the effect space of $S$ is the full hypercube that is dual to the simplex.
For such a system, this is the no-restriction hypothesis~\cite{chiribellapurification}: every effect that is mathematically well defined on the state space is an effect of the theory.

\emph{Part (c): every substochastic map on $\Lambda$ is the action of some transformation of the theory on the states of $S$.} The argument is closely related to that of Ref.~\cite{rolino2025minimal}. By part (b), one can implement the ideal classical measurement on $S$, whose outcome $\lambda$ says which vertex the system is in. Since we take GPTs to be closed under classical control, one can follow this measurement by a procedure that depends on its outcome: discard the system, prepare a second system afresh in a vertex $\lambda'$, and report an outcome $k$, where the pair $(k,\lambda')$ is chosen at random with any desired probabilities $t_k(\lambda'|\lambda)$. This yields an instrument whose element for the outcome $k$ acts on the states of $S$ as the substochastic map $t_k$. In this way one can generate any set of substochastic maps on $\Lambda$ that sum to a stochastic map, and hence any substochastic map at all, which completes the proof that $S$ is locally simplicial. If $S'$ is another irreality-free system, with vertex set $\Lambda'$, then preparing the vertex $\lambda'$ on $S'$ instead shows in the same way that every substochastic map from $\Lambda$ to $\Lambda'$ is the action of some transformation from $S$ to $S'$ on the states of $S$.

\emph{Part (d): if every system is irreality-free and the theory is tomographically local, then the theory is classical probability theory.}
Let $S_1$ and $S_2$ be systems of the theory, with vertex sets $\Lambda_1$ and $\Lambda_2$, and let $[\lambda]$ and $[\kappa]$ denote the vertices of $S_1$ and $S_2$ that are labelled by $\lambda\in\Lambda_1$ and $\kappa\in\Lambda_2$.
Their composite $S_1S_2$ is itself a system of the theory.
By the assumption of part (d) it is irreality-free, so by parts (a), (b) and (c) it is locally simplicial.
In particular, its state space is a simplex.
What remains is to identify the vertices of this simplex.
We show that they are exactly the product states $[\lambda]\otimes[\kappa]$, so that the vertex set of the composite is $\Lambda_1\times\Lambda_2$, which is the composition rule of classical probability theory.
We do this in three steps.
Tomographic locality enters in the first step, and once more at the end, for the transformations.

\emph{Step 1: every state of the composite is a mixture of the product states $[\lambda]\otimes[\kappa]$.}
Let $\ef_{\lambda}$ denote the effect of the ideal classical measurement on $S_1$ (from part (b) above) that has probability one on the vertex $[\lambda]$ and probability zero on every other vertex of $S_1$, and let $\mathbf{f}_{\kappa}$ denote the analogous effect on $S_2$.
Take an arbitrary state $\Psi_{S_1S_2}$ of the composite, and let
\begin{equation}\label{eq:jointprob-new}
p(\lambda,\kappa):=(\ef_{\lambda}\otimes\mathbf{f}_{\kappa})(\Psi_{S_1S_2})
\end{equation}
be the probability distribution over the outcomes $\lambda$ and $\kappa$ of the two ideal measurements in this state.
An effect on a simplex is fixed by its values on the vertices, so every effect $\ef$ on $S_1$ can be written as $\ef=\sum_{\lambda}\ef([\lambda])\,\ef_{\lambda}$, and every effect $\mathbf{f}$ on $S_2$ as $\mathbf{f}=\sum_{\kappa}\mathbf{f}([\kappa])\,\mathbf{f}_{\kappa}$.
By linearity, the probability of any product effect is therefore
\begin{align}
(\ef\otimes\mathbf{f})(\Psi_{S_1S_2})
&=\sum_{\lambda,\kappa}\ef([\lambda])\,\mathbf{f}([\kappa])\,p(\lambda,\kappa) \nonumber\\
&=(\ef\otimes\mathbf{f})\Big(\sum_{\lambda,\kappa}p(\lambda,\kappa)\,[\lambda]\otimes[\kappa]\Big) ,\label{eq:productstatistics-new}
\end{align}
where the second line holds because $\ef\otimes\mathbf{f}$ assigns the probability $\ef([\lambda])\,\mathbf{f}([\kappa])$ to the product state $[\lambda]\otimes[\kappa]$.
So $\Psi_{S_1S_2}$ and the mixture $\sum_{\lambda,\kappa}p(\lambda,\kappa)\,[\lambda]\otimes[\kappa]$ assign the same probability to every product effect.
By tomographic locality, they are therefore the same state:
\begin{equation}\label{eq:separable-new}
\Psi_{S_1S_2}=\sum_{\lambda,\kappa}p(\lambda,\kappa)\,[\lambda]\otimes[\kappa] .
\end{equation}

\emph{Step 2: every vertex of the composite is a product state.}
A vertex is a pure state, so it cannot be written as a mixture of other states.
The product states $[\lambda]\otimes[\kappa]$ are distinct states for distinct pairs $(\lambda,\kappa)$, since the effect $\ef_{\lambda}\otimes\mathbf{f}_{\kappa}$ has probability one on $[\lambda]\otimes[\kappa]$ and probability zero on every other one.
So when $\Psi_{S_1S_2}$ is a vertex, the mixture in Eq.~\eqref{eq:separable-new} has a single term, and $\Psi_{S_1S_2}=[\lambda]\otimes[\kappa]$ for some pair $(\lambda,\kappa)$.

\emph{Step 3: every product state $[\lambda]\otimes[\kappa]$ is a vertex of the composite.}
The product state $[\lambda]\otimes[\kappa]$ is a state of the composite, so it is a mixture of vertices, and by step 2 each of these vertices is a product state $[\lambda']\otimes[\kappa']$.
Let $V$ be the set of pairs $(\lambda',\kappa')$ for which $[\lambda']\otimes[\kappa']$ is a vertex. Then
\begin{equation}\label{eq:productmixture}
[\lambda]\otimes[\kappa]=\sum_{(\lambda',\kappa')\in V}q(\lambda',\kappa')\,[\lambda']\otimes[\kappa']
\end{equation}
for some probabilities $q(\lambda',\kappa')$.
Now apply the effect $\ef_{\lambda}\otimes\mathbf{f}_{\kappa}$ to both sides.
It has probability one on $[\lambda]\otimes[\kappa]$ and probability zero on every other product state, so
\begin{equation}\label{eq:productweight}
1=\sum_{(\lambda',\kappa')\in V}q(\lambda',\kappa')\,\delta_{\lambda\lambda'}\,\delta_{\kappa\kappa'} .
\end{equation}
The right-hand side is $q(\lambda,\kappa)$ if the pair $(\lambda,\kappa)$ is in $V$, and zero if it is not.
Hence $(\lambda,\kappa)$ is in $V$, that is, $[\lambda]\otimes[\kappa]$ is a vertex.

Steps 2 and 3 show that the vertices of the composite are exactly the product states $[\lambda]\otimes[\kappa]$.
Nothing else needs to be shown.
Since the composite is locally simplicial, its effects, and the action of its transformations on its own states, are those of the simplicial system with vertex set $\Lambda_1\times\Lambda_2$.
By the end of part (c), the transformations from one system of the theory to another act on the states of their input system as exactly the substochastic maps between the two vertex sets (a transformation can act in no other way, since it maps states to unnormalized states).
And in a tomographically local theory, a transformation is fully determined by its action on the states of its input system~\cite{chiribellapurification,dariano2020information}.
\end{proof}

Theorem~\ref{thm:main} shows that every irreality-free system is locally simplicial. In a tomographically local theory, the converse holds as well. For every measurement $\{\ef_k\}_k$ on a locally simplicial system, the theory contains an instrument that acts on each vertex $[\lambda]$ as $T_k([\lambda])=\ef_k([\lambda])\,[\lambda]$, because these are substochastic maps that sum to the identity map. This instrument leaves undisturbed every state of the system itself, and by tomographic locality it is therefore fully nondisturbing (Lemma~\ref{lem:TL}).

\begin{proposition}\label{thm:converse}
In a tomographically local theory, a system is irreality-free if and only if it is locally simplicial, and the theory is irreality-free if and only if it is classical probability theory.
\end{proposition}

\subsection{Irrealism in tomographically nonlocal theories}\label{sec:composite}

In GPTs without tomographic locality, one direction of each equivalence in Proposition~\ref{thm:converse} can fail. First, a locally simplicial system in such a GPT can be irrealist, because an instrument that leaves all of its own states undisturbed can still disturb its joint states with other systems. An example in fermionic quantum theory is given in Ref.~\cite{dariano2020information}. Another example, in a theory all of whose systems have simplicial state spaces, is the minimal strongly causal bilocal classical theory~\cite{rolino2025minimal}. Second, an irreality-free theory need not be classical probability theory, because its systems, which are all locally simplicial, can compose by a rule other than that of classical probability theory. This is what happens in bilocal classical theory~\cite{dariano2020classicality} and latent classical theories~\cite{soltani2025decoupling}, where every system is individually irreality-free, but where composition of two systems leads to the appearance of extra, holistic degrees of freedom.

Without tomographic locality, an instrument that leaves every state of a system $S$ undisturbed may nonetheless disturb some joint states, but only in a limited way.
To state this, we use the fact that every joint state $\Psi_{SE}$ of $S$ and another system $E$ splits uniquely as
\begin{equation}\label{eq:decomposition}
\Psi_{SE}=v+h ,
\end{equation}
where $v$ lies in the span of the product states and $h$ is \emph{holistic}, meaning that $(\ef_S\otimes\mathbf{f}_E)(h)=0$ for all effects $\ef_S$ on $S$ and $\mathbf{f}_E$ on $E$~\cite{baldijao2026tomographically}.
We call $v$ the \emph{tomographically-local component} of $\Psi_{SE}$ and $h$ its \emph{holistic component}.
(In general $v$ and $h$ are vectors that are not themselves GPT states.)

\begin{lemma}\label{lem:holistic}
In any GPT, let $\{T_k\}_k$ be an instrument on a system $S$, such that the marginal instrument $T:=\sum_kT_k$ leaves every state of $S$  undisturbed.
Then $T$ can change only the holistic component of a joint state: if $\Psi_{SE}=v+h$ as in Eq.~\eqref{eq:decomposition}, then
\begin{equation}\label{eq:holisticchange}
(T\otimes\id_E)(\Psi_{SE})=v+h' ,
\end{equation}
where $h'=(T\otimes\id_E)(h)$ is holistic.
\end{lemma}

\begin{proof}
We show that $T\otimes\id_E$ leaves $v$ unchanged and maps $h$ to a holistic vector.
First, $v$ is a linear combination of product states $\st_S\otimes\st_E$, and $(T\otimes\id_E)(\st_S\otimes\st_E)=T(\st_S)\otimes\st_E=\st_S\otimes\st_E$, because $T$ leaves every state of $S$ unchanged.
So $(T\otimes\id_E)(v)=v$, and hence $(T\otimes\id_E)(\Psi_{SE})=v+h'$ with $h'=(T\otimes\id_E)(h)$.
Second, for all effects $\ef_S$ on $S$ and $\mathbf{f}_E$ on $E$,
\begin{equation}\label{eq:holisticpreserved}
(\ef_S\otimes\mathbf{f}_E)(h')=\big((\ef_S\circ T)\otimes\mathbf{f}_E\big)(h)=0 ,
\end{equation}
because $\ef_S\circ T$ is an effect on $S$ and $h$ is holistic.
So $h'$ is holistic.
\end{proof}

So no pair of local measurements can detect the disturbance that such an instrument causes.
In a tomographically local theory joint states have no holistic component, and Lemma~\ref{lem:holistic} reduces to Lemma~\ref{lem:TL}.

Whether the holistic component changes depends on which instruments the theory contains.
By the lemma, a system $S$ is irreality-free exactly when every measurement on it has an instrument that leaves undisturbed both the states of $S$ and the holistic component of every joint state.
Two examples illustrate the two possibilities.
In bilocal classical theory~\cite{dariano2020classicality}, joint states have holistic components, but every measurement has a fully nondisturbing instrument. As such, it is fully irreality-free, even though it is tomographically nonlocal.
A single mode of fermionic quantum theory, in contrast, is locally simplicial, and yet the measurement of its occupation number has no fully nondisturbing instrument.
Two modes can be in the pure state $(\ket{00}+\ket{11})/\sqrt2$, where $\ket{0}$ and $\ket{1}$ are the states of a mode with occupation number zero and one.
Because of the parity superselection rule, the effects on a single mode are diagonal in the occupation number.
So the tomographically-local component of this state is the mixture $\tfrac12\dyad{00}+\tfrac12\dyad{11}$, and its holistic component is the coherence between $\ket{00}$ and $\ket{11}$.
The projective measurement of the occupation number of one mode leaves every state of that mode undisturbed, and it destroys this coherence~\cite{dariano2020information}.
So does every other instrument for this measurement: its operation for the outcome $0$ annihilates $\ket{1}$, and its operation for the outcome $1$ annihilates $\ket{0}$, so for each outcome the two modes are left in a product state.
Contrast this with two qubits in the state $(\ket{00}+\ket{11})/\sqrt2$.
A measurement of $\sigma_z$ on the first qubit also destroys the coherence.
But no instrument for this measurement leaves every state of that qubit undisturbed: an instrument that leaves $\ket{0}$ and $\ket{1}$ undisturbed is the projective one, which disturbs $\ket{{+}x}$.
The irrealism of a qubit can be seen locally, and that of a fermionic mode is purely holistic.

We now turn to entanglement. A tomographically local irreality-free theory has no entangled states, since it is classical probability theory (Theorem~\ref{thm:main}). Without tomographic locality it can have them, but only in a restricted way.
In a theory that is not tomographically local, entanglement generally comes in two forms~\cite{baldijao2026tomographically}.
A joint state $\Psi_{SE}=v+h$ has \emph{tomographically-nonlocal entanglement} if its holistic component $h$ is nonzero, and \emph{tomographically-local entanglement} if its tomographically-local component $v$ is not a separable state (a mixture of product states).
An irreality-free system has no entanglement of the second form with any other system.

\begin{proposition}\label{prop:noTLE}
Let $S$ be an irreality-free system, and let $\Psi_{SE}$ be a joint state of $S$ and any other system $E$. 
Then $\Psi_{SE}$ has no tomographically-local entanglement.

In more detail, its tomographically-local component is
\begin{equation}\label{eq:cqgpt}
v=\sum_\lambda p_\lambda\,[\lambda]\otimes\sigma_\lambda ,
\end{equation}
where $[\lambda]$ are the vertices of the (simplicial) state space of $S$, and $p_\lambda$ and $\sigma_\lambda$ are the probabilities and steered states that would arise if a maximally informative measurement was done on $S$.
\end{proposition}

\begin{proof}
Let $[\lambda]$ denote the vertices of $S$, and let $\ef_\lambda$ be the effect on $S$ that has probability one on the vertex $[\lambda]$ and probability zero on every other vertex.
It is an effect of the theory because $S$ is irreality-free, and hence locally simplicial (Theorem~\ref{thm:main}).
Applying it to $S$ in the state $\Psi_{SE}$ leaves $E$ in the unnormalized state $(\ef_\lambda\otimes\id_E)(\Psi_{SE})=:p_\lambda\,\sigma_\lambda$.
This defines the probability $p_\lambda$ and, when $p_\lambda\neq0$, the state $\sigma_\lambda$ of $E$.
Now let $\mathbf{f}_E$ be any effect on $E$.
The conditional state $\Psi_{S|\mathbf{f}}$ of Eq.~\eqref{eq:conditionalstate} is an unnormalized state of $S$, and hence a combination of the vertices of $S$ with nonnegative coefficients.
The coefficient of $[\lambda]$ is $\ef_\lambda(\Psi_{S|\mathbf{f}})=(\ef_\lambda\otimes\mathbf{f}_E)(\Psi_{SE})=p_\lambda\,\mathbf{f}_E(\sigma_\lambda)$, so
\begin{equation}\label{eq:conditionalsimplex}
\Psi_{S|\mathbf{f}}=\sum_\lambda p_\lambda\,\mathbf{f}_E(\sigma_\lambda)\,[\lambda] .
\end{equation}
Applying any effect $\ef_S$ on $S$ to both sides gives
\begin{align}
(\ef_S\otimes\mathbf{f}_E)(\Psi_{SE})&=\sum_\lambda p_\lambda\,\ef_S([\lambda])\,\mathbf{f}_E(\sigma_\lambda) \nonumber\\
&=(\ef_S\otimes\mathbf{f}_E)\Big(\sum_\lambda p_\lambda\,[\lambda]\otimes\sigma_\lambda\Big) .\label{eq:cqstatistics}
\end{align}
So $\Psi_{SE}$ and the separable state $\sum_\lambda p_\lambda\,[\lambda]\otimes\sigma_\lambda$ assign the same probability to every product effect.
So if these two states differ, they differ only by a holistic vector.
Since the separable state lies in the span of the product states, it is therefore the tomographically-local component of $\Psi_{SE}$, by the uniqueness of the decomposition in Eq.~\eqref{eq:decomposition}.
This component is a separable state, so $\Psi_{SE}$ has no tomographically-local entanglement.
\end{proof}

Equation~\eqref{eq:cqgpt} has the form of Eq.~\eqref{eq:cq}, which characterizes the quantum states for which an observable $A$ on $S$ is real. There, $S$ and $E$ are correlated only through the value of $A$; here, the tomographically-local component correlates them only through the vertex of $S$.
The correlations that local measurements reveal between an irreality-free system $S$ and any other system $E$ are therefore of the kind that a shared classical variable explains.
In particular, because states without tomographically-local entanglement are useless for Bell nonlocality, steering, and teleportation in any GPT~\cite{baldijao2026tomographically}, no state of $SE$ can achieve any of these tasks between $S$ and $E$. In an irreality-free theory this holds for every pair of systems.

The proof of Proposition~\ref{prop:noTLE} uses only that $S$ is locally simplicial.
So its conclusion holds as well for a locally simplicial system that is irrealist, such as a fermionic mode.
Irreality-freeness itself constrains more than the tomographically-local component.
What all irreality-free systems have in common, with or without tomographic locality, is the following property of their pure joint states.

\begin{proposition}\label{prop:composite}
If an irreality-free system $S$ and any other system $E$ are in a pure joint state, then the state of $S$ is pure, and local measurements on $S$ and on $E$ show no correlations.

\noindent Formally: every pure joint state $\Psi_{SE}$ of $S$ and another system $E$ has a pure marginal state $[\lambda]$ on $S$, and for all effects $\ef_S$ on $S$ and $\mathbf{f}_E$ on $E$,
\begin{equation}\label{eq:uncorrelated}
(\ef_S\otimes\mathbf{f}_E)(\Psi_{SE})=\ef_S\big([\lambda]\big)\,\mathbf{f}_E(\Psi_E) ,
\end{equation}
where $\Psi_E$ is the marginal state of $E$.
\end{proposition}

\begin{proof}
Let $\Psi_{SE}$ be a pure joint state of $S$ and another system $E$, with marginal states $\Psi_S:=(\id_S\otimes\un_E)(\Psi_{SE})$ and $\Psi_E:=(\un_S\otimes\id_E)(\Psi_{SE})$, where $\un_S$ and $\un_E$ are the unit effects on $S$ and on $E$.
By Theorem~\ref{thm:main}, the state space of $S$ is a simplex, and the theory contains the measurement that identifies the vertex, whose effect $\ef_\lambda$ has probability one on the vertex $[\lambda]$ and probability zero on every other vertex.
Since $S$ is irreality-free, this measurement has a fully nondisturbing instrument $\{T_\lambda\}_\lambda$.

\emph{The marginal state of $S$ is pure.}
The instrument leaves every vertex $[\lambda']$ of $S$ undisturbed, so by Eq.~\eqref{eq:eigen}, $T_\lambda([\lambda'])=\ef_\lambda([\lambda'])\,[\lambda']$.
That is, $T_\lambda$ leaves the vertex $[\lambda]$ unchanged and maps every other vertex to zero.
Since $\Psi_S$ is a mixture of the vertices, in which $[\lambda]$ has the weight $\ef_\lambda(\Psi_S)$, it follows that $T_\lambda(\Psi_S)=\ef_\lambda(\Psi_S)\,[\lambda]$.
The instrument also leaves the joint state undisturbed:
\begin{equation}\label{eq:purenondisturbed-new}
\sum_\lambda\,(T_\lambda\otimes\id_E)(\Psi_{SE})=\Psi_{SE} .
\end{equation}
The left-hand side is a sum of unnormalized joint states.
Each of them must be proportional to $\Psi_{SE}$, because a pure state cannot be written as a mixture of other states.
The normalization factor is the probability of the outcome $\lambda$, namely $\ef_\lambda(\Psi_S)$, so
\begin{equation}\label{eq:pureeigen-new}
(T_\lambda\otimes\id_E)(\Psi_{SE})=\ef_\lambda(\Psi_S)\,\Psi_{SE} .
\end{equation}
Now apply the unit effect $\un_E$ to $E$ on both sides.
On the left-hand side, $T_\lambda$ acts on $S$ and $\un_E$ acts on $E$, so the two can be applied in either order, and the result is $T_\lambda(\Psi_S)=\ef_\lambda(\Psi_S)\,[\lambda]$.
On the right-hand side the result is $\ef_\lambda(\Psi_S)\,\Psi_S$.
So $\Psi_S=[\lambda]$ for every outcome $\lambda$ whose probability $\ef_\lambda(\Psi_S)$ is nonzero.
There is therefore exactly one such outcome, and $\Psi_S$ is the corresponding vertex.

\emph{Local measurements show no correlations.}
By Proposition~\ref{prop:noTLE}, $\Psi_{SE}$ assigns to every product effect the same probability as the state $\sum_{\lambda'}p_{\lambda'}\,[\lambda']\otimes\sigma_{\lambda'}$, where $p_{\lambda'}=\ef_{\lambda'}(\Psi_S)$.
Since $\Psi_S=[\lambda]$, only the term with $\lambda'=\lambda$ is present, and this state is $[\lambda]\otimes\sigma_\lambda$.
Its marginal state on $E$ is $\sigma_\lambda$, and it must equal $\Psi_E$, because the two states assign the same probability to every effect of the form $\un_S\otimes\mathbf{f}_E$.
So $\Psi_{SE}$ assigns to every product effect the same probability as $[\lambda]\otimes\Psi_E$, which is Eq.~\eqref{eq:uncorrelated}.
\end{proof}

For a theory all of whose systems are irreality-free, these results give the following.

\begin{corollary}\label{cor:theories}
In an irreality-free theory:
\begin{enumerate}[leftmargin=2.1em,label=(\roman*)]
\item every pure joint state of two systems has pure marginal states, and no local measurements distinguish it from the product of these marginal states;
\item every entangled state has tomographically-nonlocal entanglement only;
\item the theory is classical probability theory if and only if it has no entangled states;
\item if the theory is not classical probability theory, it has two pure joint states that a joint measurement distinguishes perfectly and that no local measurements distinguish at all.
\end{enumerate}
\end{corollary}

\begin{proof}
(i) Let $\Psi_{S_1S_2}$ be a pure joint state of two systems $S_1$ and $S_2$.
By Proposition~\ref{prop:composite}, applied once to $S_1$ and once to $S_2$, its marginal states are pure states $[\lambda]$ and $[\kappa]$, and $(\ef\otimes\mathbf{f})(\Psi_{S_1S_2})=\ef([\lambda])\,\mathbf{f}([\kappa])$ for all effects $\ef$ on $S_1$ and $\mathbf{f}$ on $S_2$.
This is the probability that $\ef\otimes\mathbf{f}$ assigns to the product state $[\lambda]\otimes[\kappa]$.
In particular, local measurements on a pure joint state show no correlations.

(ii) By Proposition~\ref{prop:noTLE}, no joint state has tomographically-local entanglement, that is, the tomographically-local component of every joint state is separable.
A joint state whose holistic component is zero is equal to its tomographically-local component, and is therefore separable.
Hence every entangled state has a nonzero holistic component.

(iii) Classical probability theory has no entangled states.
Conversely, suppose that no joint state is entangled.
Then every joint state is a mixture of product states, so its holistic component is zero, and by the uniqueness of the decomposition in Eq.~\eqref{eq:decomposition} it is determined by the probabilities that it assigns to product effects.
The theory is therefore tomographically local,\footnote{This step from the absence of entangled states to tomographic locality is a special case of a result of Ref.~\cite{dariano2020classical}.} and by Theorem~\ref{thm:main} it is classical probability theory.

(iv) Suppose that the theory is not classical probability theory. By part (iii) it has an entangled state, and hence an entangled pure state $\Phi$ of two systems $S_1$ and $S_2$, since a mixture of separable states is separable. By part (i), the marginal states of $\Phi$ are pure states $[\lambda]$ and $[\kappa]$. The product state $[\lambda]\otimes[\kappa]$ is a state of the composite, and so a mixture of pure states. Their marginal states on $S_1$ mix to $[\lambda]$, and those on $S_2$ mix to $[\kappa]$. Since $[\lambda]$ and $[\kappa]$ are pure, each of these pure joint states has the marginal states $[\lambda]$ and $[\kappa]$. At least one of them, $\Phi'$, differs from $\Phi$, because $[\lambda]\otimes[\kappa]$ is not entangled. The states $\Phi$ and $\Phi'$ are distinct vertices of the simplex of the composite, so the ideal measurement on the composite distinguishes them perfectly. By part (i), both assign to every product effect the same probability as $[\lambda]\otimes[\kappa]$.
\end{proof}

So an irreality-free theory can differ from classical probability theory only by carrying tomographically-nonlocal entanglement.
This entanglement is useless for Bell nonlocality, steering, and teleportation, but by part (iv) it is not useless altogether: the two states of part (iv) hide a bit perfectly from parties who are restricted to local operations and classical communication~\cite{baldijao2026tomographically}.

\section{Discussion}\label{sec:discussion}

\subsection{Relating irrealism and contextuality}\label{sec:context}

Generalized noncontextuality~\cite{Spekkens2005,schmid2024structure} is the best-motivated foundational notion of classical-explainability for a given theory or phenomenon~\cite{schmid2024addressing,schmid2021guiding}. A GPT or GPT fragment~\cite{selby2023accessible} is consistent with noncontextuality if and only if there exists a linear and diagram-preserving embedding of it into the strictly classical GPT~\cite{SchmidGPT,schmid2024structure}. In other words, these are exactly the GPTs for which there exists an ontological model.

Focusing only on preparations and measurements, then, a proof of the failure of generalized noncontextuality clearly implies irrealism, since any irreality-free system is locally simplicial and hence can trivially embed into a simplicial system---itself.

\begin{corollary}\label{cor:context}
Every irreality-free system is consistent with noncontextuality, but not conversely.
\end{corollary}

The converse fails because there are many theories that embed into a simplicial system but are not themselves locally simplicial. The toy bit~\cite{Spekkens2007} is a classic example, as is any valid GPT system constructed as a (nonsimplicial) subset of the states and effects of a locally simplicial one. Such {\em epistemically restricted theories}~\cite{Spekkens2007,Bartlett2012,Spekkens2016,Catani_2023,catani2022replycommentwhyinterference} are classically-explainable (consistent with noncontextuality), but they contain irrealism (they are not strictly classical).

Consider now a theory as a whole. A classical explanation must then also account for the transformations of the theory and for the way in which its systems compose, not just experiments involving states and effects on a single system. This is a stronger requirement than the simplex-embeddability of every system of the theory. An irreality-free theory that is tomographically local is clearly noncontextual, as (by Theorem~\ref{thm:main}) it is just classical probability theory, which trivially embeds into itself.

\begin{corollary}\label{cor:contexttheory}
Among tomographically local theories: the (unique) irreality-free theory is consistent with noncontextuality, but not conversely.
\end{corollary}

Without tomographic locality, an irreality-free theory may or may not admit an ontological model~\cite{soltani2025noncontextual}, and so may or may not be consistent with noncontextuality. The bilocal classical theory does, while some of the latent classical theories do not~\cite{soltani2025decoupling}. In the latter theories every system is simplex-embeddable, as Corollary~\ref{cor:context} requires, so what prevents the existence of any linear and diagram-preserving embedding is the exotic composition rule. More generally, by Corollary~\ref{cor:theories}, an irreality-free theory can be contextual only if it has tomographically-nonlocal entanglement: without entangled states it is classical probability theory. So a proof of contextuality that relies on how processes compose is a proof of irrealism if the theory is tomographically local, but not in general.

\subsection{Experimental tests of irrealism via theory-agnostic tomography}\label{sec:experiments}

If one could prove that {\em every} implementation of a given measurement was disturbing, then one would have demonstrated irrealism. No experiment can achieve this, however, since it can test only particular implementations of the measurement, all of which will have some noise. This is the clumsiness loophole~\cite{wilde2012addressing} of the macroscopic realism literature---i.e., the difference between noninvasive measurability and realized noninvasiveness~\cite{Schmid2024reviewreformulation}.

However, irrealism can be tested with minimal assumptions by theory-agnostic tomography~\cite{bounding2021,grabowecky2021experimentally}. In this protocol, one implements many different measurements on many different preparations of a system. Nothing is assumed beforehand about which states and effects these procedures realize, or about the theory that governs the system. Instead, one {\em finds from the data} the GPT states and effects that reproduce the observed frequencies. These realized states and effects form a \emph{fragment}~\cite{selby2023accessible} of the \emph{true system}, that is, of the unknown GPT system that describes the system in the true theory.

This protocol is well suited to testing irrealism for two reasons. First, irrealism is a claim about the true theory, whatever it is, and theory-agnostic tomography lets us characterize the true theory without presupposing what it is. (In contrast, the experimental assessment of the observable--state criterion in Ref.~\cite{dieguez2022experimental} obtains the state by quantum state tomography, and so presupposes quantum theory.) Second, the analysis needs no assumption about how the implemented measurements disturb the system, so the loophole just described does not arise.

Theory-agnostic tomography does rely on one nontrivial assumption, known as \emph{tomographic completeness}~\cite{bounding2021,Schmid2024reviewreformulation}: that the implemented measurements suffice to distinguish any two states of the true system, and that the implemented preparations suffice to distinguish any two effects on it. Equivalently, the realized states and effects must span the full state and effect space of the true system.
For the purposes of assessing noncontextuality or irrealism, however, one requires only the weaker assumption of \emph{relative tomographic completeness}~\cite{Schmid2025shadowssubsystemsof}: that the implemented preparations and measurements are tomographically complete for each other (but not necessarily for all possible preparations and measurements on the full, true system). The fragment found from the data in this case is necessarily a genuine GPT subsystem~\cite{Schmid2025shadowssubsystemsof,muller2023testing} of the true system, even though the true system may have further states and effects, outside the span of the realized ones.

Recall that a fragment is consistent with noncontextuality if and only if it embeds linearly into some simplicial system (as can be decided by a linear program~\cite{Selby2024}, or by a complete set of noncontextuality inequalities~\cite{schmid2018ineq}). In an irreality-free system, in contrast, the states and effects must be {\em exactly} those of a simplicial system.

No matter which of the two assumptions one makes, any real experiment is somewhat noisy, and so never realizes all of the states and effects of the true system. Thus, whether the true system is locally simplicial or merely simplex-embeddable, the fragment $F$ that is found from the data embeds into a simplicial system as a strict subset of its states and effects. So for both tests of irrealism and tests of noncontextuality, all one can test is simplex-embeddability or not (even though in the former case one would prefer to test exact simpliciality or not).

Under the weaker assumption of relative tomographic completeness, one does not know the true GPT dimension, so for both kinds of tests, one must test for embeddings into simplicial systems of arbitrary dimensions, and the two kinds of tests coincide. A fragment that is found to embed is consistent with noncontextuality, but this allows no conclusion about irrealism: the true system may be irreality-free, or irrealist like the toy bit~\cite{Spekkens2007}.

A difference between the two kinds of tests does arise when tomographic completeness is assumed, in which case one learns the dimension $d$ of the true system from the tomography.
An irreality-free system of dimension $d$ must itself have exactly the states and effects of the simplicial system with $d$ pure states, whereas a noncontextual system of dimension $d$ may embed into {\em any} simplicial system, which may have more than $d$ pure states. (These extremal states are ontic states, and there is no reason there should be the same number of them as there are operational dimensions.) Thus for the former, one need only check for embeddings into the simplicial system with $d$ pure states, while assessments of noncontextuality must allow for embeddings into simplicial systems of any dimension.

We can summarize all this as follows.

\begin{proposition}\label{prop:experiments}
Consider a fragment $F$ of dimension $d$ that is found by theory-agnostic tomography.
\begin{enumerate}[leftmargin=2.1em,label=(\alph*)]
\item Assuming only relative tomographic completeness, the experiment demonstrates irrealism if and only if it is a proof of the failure of generalized noncontextuality. That is, the true system can be irreality-free if and only if $F$ embeds into some simplicial system.
\item Assuming full tomographic completeness, the true system can be irreality-free if and only if $F$ embeds into the simplicial system with $d$ pure states (whereas it can be noncontextual if and only if $F$ embeds into some simplicial system, possibly one with more than $d$ pure states).
\end{enumerate}
\end{proposition}

So if one assumes full tomographic completeness, irrealism can be demonstrated even without a proof of contextuality: by a fragment that is consistent with noncontextuality, but that embeds {\em only} into simplicial systems with more than $d$ pure states. An example is the fragment of a rebit that consists of the states $\ket{0}$, $\ket{1}$, $\ket{{+}x}$ and $\ket{{-}x}$ and the measurements of $\sigma_z$ and $\sigma_x$. Its normalized states form a square, so its GPT dimension is three. It embeds into the simplicial system with four pure states, but not into the one with three (see Appendix~D of Ref.~\cite{SchmidGPT}). Imagine, then, that this is the fragment found by theory-agnostic tomography in some experiment with four preparations and two measurements. What one can conclude about the true system depends on which assumption one makes.

Suppose first that one assumes only relative tomographic completeness. Then the true system may have states and effects outside the span of the realized ones, and so it could be exactly the simplicial system with four pure states. Label these pure states by $1$, $2$, $3$ and $4$. The four preparations would then be the equal mixtures of the pure states $1$ and $2$, of $3$ and $4$, of $1$ and $3$, and of $2$ and $4$, respectively; one measurement would reveal whether the pure state is in $\{1,2\}$ or in $\{3,4\}$, and the other whether it is in $\{1,3\}$ or in $\{2,4\}$. (This is how the toy theory~\cite{Spekkens2007} reproduces these statistics.) The experiment would simply have explored only a three-dimensional part of a four-dimensional system: it would never have prepared a pure state, or measured which pure state the system is in. Since this simplicial system is irreality-free, the experiment does not demonstrate irrealism.

Suppose instead that one assumes full tomographic completeness (as would be the case, for example, if the true system were a rebit). Then the true system has no states or effects outside the span of the realized ones, so its dimension is three. If it were irreality-free, its states and effects would be those of the simplicial system with three pure states (Theorem~\ref{thm:main}), and the fragment does not embed into that system. So the experiment demonstrates irrealism, although it is not a proof of contextuality.

\subsection{The role of classical control}\label{sec:assumptions}

We have assumed that every GPT is closed under classical control (an assumption sometimes called strong causality~\cite{rolino2025minimal}), so that the choice of which process is implemented can depend on classical variables, such as the outcomes obtained in earlier measurements.
This was used in particular for part (c) of the proof of Theorem~\ref{thm:main} to ensure that arbitrary substochastic instruments can be generated (by following the completely informative, nondisturbing measurement with a preparation that depends on its outcome). If one considered more exotic GPTs without this property, a theory could be irrealist merely because its operations are restricted. For example, systems in the minimal classical theory of Ref.~\cite{erba2023measurement} have the states, the effects and the composition rule of classical probability theory, but all measurements are destructive, and later processes cannot depend on the outcomes of earlier measurements. This exotic property forces every nontrivial measurement to be disturbing, and so the theory is irrealist. The minimal strongly causal bilocal classical theory~\cite{rolino2025minimal}, in contrast, is closed under classical control, and it is irrealist for a different reason: it is not tomographically local, and its instruments disturb joint states (Sec.~\ref{sec:composite}).

\subsection{Relation to macroscopic realism}\label{sec:macrorealism}

Leggett and Garg introduced a notion of classicality known as macroscopic realism~\cite{leggett1985quantum}, which was shown in Ref.~\cite{Schmid2024reviewreformulation} to be characterized as
the demand that macroscopic systems are locally simplicial. So a tomographically local theory is irreality-free exactly when it satisfies macroscopic realism---but for all systems, not just macroscopic ones.

We note also that the states for which a given observable is real are the mixtures of the eigenstates of that observable, which is what operational eigenstate-mixture macrorealism (a strong reading of macroscopic realism per se) requires in the formulation of Maroney and Timpson~\cite{maroney2014quantumvsmacrorealism}.

\subsection{Relation to incompatibility}\label{sec:incompatibility}

Incompatibility implies irrealism. Any fully nondisturbing measurement would be compatible with all other measurements, since any other measurement could simply be done after it to get the information accessible by both measurements simultaneously. Hence all the measurements on an irreality-free system are compatible.

But irrealism does not in general imply incompatibility. A single mode in fermionic quantum theory~\cite{dariano2020information} is locally simplicial, so all of its measurements are compatible, and yet it is irrealist (Sec.~\ref{sec:composite}). The same can happen in a tomographically local theory. Consider the subtheory of quantum theory in which the only measurements on a qubit are the postprocessings of one informationally complete measurement, and whose operations are only those that can be built from these measurements, preparations of states, permutations of systems, and classical control. All the measurements on this qubit are compatible, since they are postprocessings of a single measurement. Yet because that measurement is informationally complete, the state space of the qubit is still the Bloch ball, so the qubit is irrealist (Theorem~\ref{thm:main}). For suitable choices of this measurement, the qubit is even contextual~\cite{selby2023contextuality}, so that irrealism can be demonstrated experimentally without incompatible measurements, assuming only relative tomographic completeness (Proposition~\ref{prop:experiments}). The first of these examples is not tomographically local, and the second violates the no-restriction hypothesis~\cite{chiribellapurification} (that every measurement that is mathematically well defined on the state space is a measurement of the theory). In a tomographically local theory that satisfies the no-restriction hypothesis, irrealism does imply incompatibility. For if all the measurements on a system are compatible, then its state space is a simplex~\cite{plavala2016all}, and by the no-restriction hypothesis the theory contains the measurement that identifies the vertex. By classical control, every measurement on the system can then be implemented by identifying the vertex, preparing that vertex afresh, and postprocessing the outcome. This implementation leaves every state of the system undisturbed, so it is fully nondisturbing (Lemma~\ref{lem:TL}), and the system is irreality-free. In a tomographically local theory that satisfies the no-restriction hypothesis, then, a system is irrealist if and only if some of its measurements are incompatible.

\section{Conclusions}\label{sec:conclusions}
The irrealism literature is built around the intuition that measurement disturbance is a central way in which a theory can depart from the classical worldview. We have shown here that taking this particular idea seriously in a manner following that literature, one ultimately ends up classifying a unique tomographically local GPT as irreality-free, namely, the one describing classical probability theory. This justifies the intuition, but also shows that irrealism is a very weak form of nonclassicality. The broader set of classically-explainable GPTs consists of the GPT subtheories of this unique strictly classical GPT; these are exactly the GPTs consistent with generalized noncontextuality.

In contrast, we are not persuaded by the proposal that the observable--state criterion determines whether an observable has a definite value. We have argued that BA's approach is a proposal towards a new interpretation of quantum theory, in which the eigenstate--eigenvalue link is extended from pure states to density operators. As it stands, this approach leads to the awkward feature that it assigns different elements of reality to one and the same situation, depending on how much information one includes in one's description. The theory-level criterion, for its part, has nothing in particular to do with whether observables have values.

Many questions remain. There is likely more to be understood about the role of tomographically-nonlocal entanglement in irreality-free theories that are not tomographically local.
One could also seek a quantitative version of part (a) of the proof of Theorem~\ref{thm:main}, showing that an instrument that disturbs the linearly dependent pure states of Eq.~\eqref{eq:relation} only slightly should distinguish them only slightly, which would be a GPT counterpart of the information--reality complementarity of Ref.~\cite{dieguez2018information}. One could also try to classify which particular composition rules an irreality-free theory can have when tomographic locality fails. Proposition~\ref{prop:composite} and the classification of Ref.~\cite{dariano2020classical} already have some results in this direction. One could also investigate whether there are interesting connections between tomographically-nonlocal entanglement~\cite{baldijao2026tomographically} and realism-based nonlocality~\cite{gomes2018nonanomalous,gomes2019resilience}. Finally, one could carry out the test of Sec.~\ref{sec:experiments}, for example on the setups that have been used to assess the observable--state criterion~\cite{dieguez2022experimental}.

\addtocontents{toc}{\protect\tocstop}% keeps the acknowledgments and the references out of the table of contents
\begin{acknowledgments}
We acknowledge helpful discussions on irrealism with Alexandre Orthey, Danilo Fucci, and Pedro Dieguez. Claude's Fable was used.
D.S. and R.D.B. were supported by the Perimeter Institute for Theoretical Physics. Research at Perimeter Institute is supported in part by the Government of Canada through the Department of Innovation, Science and Economic Development and by the Province of Ontario through the Ministry of Colleges and Universities.
J.H.S. was funded by the European Commission by the QuantERA project ResourceQ under the grant agreement UMO2023/05/Y/ST2/00143.
This work is partially carried out under IRA Programme, project no.~FENG.02.01-IP.05-0006/23, financed by the FENG program 2021-2027, Priority FENG.02, Measure FENG.02.01., with the support of the FNP.
\end{acknowledgments}

\bibliography{bib}

\end{document}